\documentclass[10pt,twocolumn,showpacs,preprintnumbers,amsmath,amssymb,aps,prl,superscriptaddress,longbibliography]{revtex4-2}
\usepackage{appendix}
\usepackage{bbm}
\usepackage{mathrsfs}
\usepackage{graphicx}
\usepackage{dcolumn}
\usepackage{bm}
\usepackage{braket}
\usepackage{amsmath}
\usepackage{amsfonts}
\usepackage[dvipsnames]{xcolor}
\usepackage[colorlinks=true,linkcolor=Blue,urlcolor=BlueViolet,citecolor=BlueViolet]{hyperref}
\usepackage{natbib}
\usepackage{multirow}

\newcommand{\rank}{\operatorname{rank}}

\begin{document}
\title{Memory requirements and learning horizons in autoregressive neural quantum states}
\author{Dongheng Qian}
\thanks{dhqian2022@gmail.com}
\affiliation{State Key Laboratory of Surface Physics and Department of Physics, Fudan University, Shanghai 200433, China}
\affiliation{Shanghai Research Center for Quantum Sciences, Shanghai 201315, China}
\affiliation{Shanghai Artificial Intelligence Laboratory, Shanghai 200232, China}
\author{Jing Wang}
\thanks{wjingphys@fudan.edu.cn}
\affiliation{State Key Laboratory of Surface Physics and Department of Physics, Fudan University, Shanghai 200433, China}
\affiliation{Shanghai Research Center for Quantum Sciences, Shanghai 201315, China}
\affiliation{Institute for Nanoelectronic Devices and Quantum Computing, Fudan University, Shanghai 200433, China}
\affiliation{Hefei National Laboratory, Hefei 230088, China}

\begin{abstract}
When neural quantum states fail, it is usually unclear whether the network is too small to represent the target state or whether training cannot find a representation that exists. Here, we address both questions for autoregressive neural quantum states and show that they are governed by different mechanisms. We first show that the size of a network is bounded from below by the information it must store at a cut, which is the sum of two contributions from the amplitudes and the phases, so that a state with uniform probabilities can still require a large memory because of its phases. Explicit recurrent networks for the two-dimensional cluster state and a family of parity-constrained states show that this bound is tight. On the other hand, we show that learnability is set by how far this information must be carried through the network. A recurrent network has an empirical learning horizon, a distance in its computational graph beyond which correlations are not learned even by much wider networks, equally for phases and probabilities. On two-dimensional lattices, local correlations exceed the horizon as the lattice grows, so that plain recurrent networks fail even at widths far above the required memory. We further demonstrate that skip connections restore learnability, and a memory that scales as the lower bound then suffices to learn both examples. Our results thus distinguish failures of neural quantum states that call for a larger memory from those that call for shorter paths through the network, thereby providing guidance for the design of more efficient architectures.
\end{abstract}

\maketitle

Neural quantum states (NQS), which encode many-body wave functions in neural networks~\cite{CarleoTroyer2017,Deng2017,Nomura2017}, have emerged as a powerful tool for quantum many-body physics~\cite{Lange2024}, from the variational search for ground states of frustrated magnets and strongly correlated electrons~\cite{Rende2026,Roth2025,Gu2025} to the reconstruction of states prepared on quantum devices~\cite{Torlai2018,Carrasquilla2019}. Improved architectures and optimizers have led to substantial gains in accuracy~\cite{LuoClark2019,Pfau2020,Hermann2020,HibatAllah2020,Viteritti2023,vonGlehn2023,Pescia2024,Geier2025,ChenHeyl2024,RendeSR2024,Goldshlager2024,LiuQianWang2026}. These improvements, however, remain largely heuristic, and a guiding principle for when and why an NQS fails is still lacking. A failure may mean that the network is too small to represent the target state, or that a compact representation exists but training does not find it, and the two call for different remedies.

On the side of representation, entanglement provides a first answer~\cite{Deng2017,Levine2019,SunQi2022,PaulEntanglement2026}, and recent works have related the required network size to the correlations of the Born distribution~\cite{Lu2026,Yang2024} or to the Walsh spectrum of the wave function~\cite{Doschl2025,Paul2026,Wang2026}. The former are built on the Born distribution and are therefore blind to the phases; the latter include the signs, but their bounds only apply to feed-forward networks and restricted Boltzmann machines~\cite{Paul2026,Wang2026}. On the side of learning, failures in frustrated systems have commonly been attributed to the sign structure~\cite{CaiLiu2018,Liang2018,SzaboCastelnovo2020,Choo2019,Westerhout2020,Wu2024,Ou2025}, and have been traced to rugged optimization landscapes~\cite{Bukov2021}, to the poor generalization of sign structures from sampled configurations~\cite{Westerhout2020}, and to the dominance of high-order parities in sign structures~\cite{Schurov2025}. Amplitudes, however, have been found to be equally hard to represent~\cite{ParkKastoryano2022} and to learn even when the exact signs are supplied~\cite{Bukov2021}. This happens even for states with a known compact representation~\cite{Yang2024}. It remains unclear under which conditions training finds a representation that exists.

In this Letter, we address both questions for autoregressive NQS~\cite{WuWangZhang2019,Sharir2020,HibatAllah2020}. These networks factorize the wave function into conditional distributions of each spin given the previous ones, so that configurations can be sampled exactly and independently, without Markov chains and their autocorrelations. All information about the spins generated so far is carried forward in a memory, such as the hidden state of a recurrent network or the key-value cache of a transformer. The size of an autoregressive network can therefore be measured simply by the size of this memory, much like the bond dimension of a sequentially generated matrix-product state~\cite{Schon2005,WuRossi2023,Levine2019}.

We first show that the memory a network needs at a cut is at least the information about the earlier spins on which the later spins depend, and that this information is the sum of two contributions, one from the amplitudes and one from the phases. This directly generalizes the scaling law of Ref.~\cite{Lu2026}, which is based on the Born distribution alone. For stabilizer states, both contributions are given by the ranks of explicit binary matrices. We illustrate the bound with two examples: the two-dimensional cluster state, whose required memory comes entirely from the phases and grows linearly with the linear size $L$ of the lattice, and a family of parity-constrained states, in which the two contributions can be tuned independently. For both, we construct standard recurrent networks whose width grows linearly with $L$, which shows that the bound is tight.

We then turn to learning and show that whether training finds a representation depends on how far the information must be carried through the network. In a minimal one-dimensional model, a single controlled-$Z$ bond between two spins, the bond is learned only when its span lies within a finite learning horizon, although only a single bit has to be stored. The horizon is the same for phases and probabilities and occurs for different recurrent architectures. It corresponds to a fixed distance in the computational graph of the network. We further show that a minor modification of the architecture, adding skip connections that shorten this distance, efficiently enlarges the horizon, so that correlations far beyond it become learnable. On a two-dimensional lattice generated column by column, nearest neighbors are up to $L$ steps apart, so that plain recurrent networks fail on both examples as $L$ grows, even at widths far above the required memory. Nevertheless, with skip connections, both examples are learned at all sizes we tested, with a memory that grows linearly with $L$, as the information at the cut does.

\emph{Information at a cut}---Consider a state of $N$ spins in a fixed product basis, with the spins generated one at a time in a fixed order, and cut the sequence after the first $n$ spins. We write a configuration as $x=(a,b)$, where $a$ denotes the spins before the cut and $b$ those after it. Each prefix $a$ defines a conditional state of the remaining spins,
\begin{equation}
 |\psi_a\rangle=\frac{1}{\sqrt{P(a)}}\sum_b\psi(a,b)\,|b\rangle,
 \label{eq:future}
\end{equation}
where $P(a)=\sum_b|\psi(a,b)|^2$ is the probability of the prefix. We group the prefixes into classes with the same conditional state, identifying states that differ only by a global phase, and let $w_k$ be the total probability of class $k$. The entropy $H=-\sum_kw_k\log_2w_k$ is the number of bits needed, on average, to specify which conditional state follows a prefix. Grouping the prefixes instead by their conditional distribution $p(b|a)=|\psi(a,b)|^2/P(a)$, which depends only on the amplitudes and is what measurements in the computational basis reveal, gives in the same way the entropy $H_{\rm amp}$. Prefixes with the same conditional state have the same conditional distribution, so that the second grouping is coarser and
\begin{equation}
 H=H_{\rm amp}+H_{\rm phase},\qquad H_{\rm phase}\ge0.
 \label{eq:split}
\end{equation}
The amplitude contribution $H_{\rm amp}$ depends only on the amplitudes $|\psi(x)|$ and is the statistical complexity of the Born distribution~\cite{CrutchfieldYoung1989,ShaliziCrutchfield2001}. The phase contribution $H_{\rm phase}$ vanishes for states with a nonnegative wave function; it is the additional information needed to distinguish conditional states with identical probabilities but different relative phases. Both terms depend on the basis and on the ordering.

We now represent such a state by an autoregressive neural network, which processes the spins one at a time in this order. For each spin, it computes from the spins before it the conditional probability and the phase of each of its values, and the wave function is the product of these factors over all spins. After the first $n$ spins, everything the network passes on to later steps forms its memory at the cut. We denote by $Q$ the number of bits the memory can hold, so that it takes at most $2^Q$ values. For recurrent networks, $Q$ is set by the width $D$: if each number is stored with $\nu$ bits, $Q=\nu D$ for tanh and GRU networks, and $Q=2\nu D$ for long short-term memory (LSTM) networks, which carry a cell state in addition to the hidden state.

\textit{Theorem 1.} Representing $\psi$ exactly requires
\begin{equation}
 Q\ge H=H_{\rm amp}+H_{\rm phase} .
 \label{eq:exact}
\end{equation}
\textit{Proof.} The network computes the conditional probabilities and phases of all later spins from its memory and the later spins alone. Two prefixes with the same memory value therefore have the same conditional state, up to a global phase, so that there are at most $2^Q$ distinct conditional states. Since the entropy of a distribution cannot exceed the logarithm of the number of its outcomes, $H\le Q$.\hfill$\square$

Simple as it is, Theorem~1 has a clear physical meaning: the left-hand side of Eq.~\eqref{eq:exact} is a property of the architecture and the right-hand side a property of the state, so that a network can represent the state only if it can store at least as much information as the state requires, and this information splits cleanly into a part due to the amplitudes and a part due to the phases. Three comments are in order. First, Theorem~1 directly generalizes the scaling law of Ref.~\cite{Lu2026}, which bounds the memory of autoregressive networks by the mutual information between the spins on the two sides of the cut under the Born distribution. This mutual information is at most $H_{\rm amp}$~\cite{Supplement}, so that Theorem~1 incorporates the phase contribution $H_{\rm phase}$, which is invisible to it. Second, the bound also constrains approximate representations: for the stabilizer states considered below, reaching fidelity $F$ requires $Q\ge H-2\log_2(1/F)$, so that a finite infidelity lowers the requirement only by a constant~\cite{Supplement}. Third, Theorem~1 is stronger than the bound set by the entanglement entropy $S_{\rm{E}}$ of the cut, since $S_{\rm{E}}\le H$. The two coincide for the stabilizer states considered below, but we construct a state of $2n$ spins with $H=n-1$ and $S_{\rm{E}}=\log_2n$, a gap that persists for approximate representations~\cite{Supplement}.

Both contributions can be computed explicitly for stabilizer states. In the computational basis, every such state takes, up to single-spin phases, the form~\cite{DehaeneDeMoor2003}
\begin{equation}
 \psi(x)\propto\delta_{Mx,s}\,(-1)^{\sum_{u<v}\Gamma_{uv}x_ux_v},
 \label{eq:stabilizer}
\end{equation}
with all arithmetic modulo 2. Its amplitudes are uniform on the configurations that satisfy the parity checks $Mx=s$, where each row of $M$ selects the spins of one check and $s$ lists their parities, and its signs come from controlled-$Z$ gates on the edges of a graph with adjacency matrix $\Gamma$.

\textit{Theorem 2.} For the state in Eq.~\eqref{eq:stabilizer},
\begin{equation}
 \begin{aligned}
 H_{\rm amp}&=\rank M_A+\rank M_B-\rank M,\\
 H_{\rm phase}&=\rank(Z_A^TCZ_B),
 \end{aligned}
 \label{eq:ranks}
\end{equation}
where $M_A$ and $M_B$ are the columns of $M$ that act on the spins before and after the cut, $C$ is the block of $\Gamma$ that connects the two sides, and the columns of $Z_A$ and $Z_B$ span the spin flips on either side that leave every check unchanged~\cite{Supplement}. In the simplest case, every independent check that involves spins on both sides of the cut contributes one bit to $H_{\rm amp}$, and every bond across the cut that shares no spin with the checks contributes one bit to $H_{\rm phase}$.

\begin{figure}[t]
 \includegraphics[width=\columnwidth]{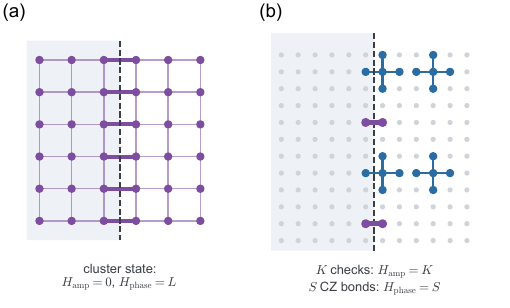}
 \caption{\label{fig:theory}Information that a network must store at the midline cut (dashed), with the spins generated column by column; the shaded spins are generated before the cut. (a) The cluster state, with a controlled-$Z$ gate on every bond: its Born distribution is uniform, $H_{\rm amp}=0$, while the $L$ bonds that cross the cut (bold) give $H_{\rm phase}=L$. (b) The family of Eq.~\eqref{eq:state} for $L=12$, $K=2$, $S=2$: parity checks on five-site crosses (blue) and controlled-$Z$ bonds (purple). Each open check contributes one bit to the amplitude part $H_{\rm amp}$ and each bond one bit to the phase part $H_{\rm phase}$; the bonds leave every Born probability unchanged.}
\end{figure}

\emph{Two examples}---We illustrate the bounds with two examples, in both of which the spins are generated column by column. The first, shown in Fig.~\ref{fig:theory}(a), is the cluster state on an $L\times L$ lattice, with a controlled-$Z$ gate on every bond. Every Born probability equals $2^{-N}$, so that $H_{\rm amp}=0$ at every cut, whereas each of the $L$ bonds that cross the vertical midline contributes one bit to the phase part, $H_{\rm phase}=L$. A network that reproduces only the measurement statistics in the computational basis therefore needs no memory, whereas by Theorem~1 any network that represents the state must store at least $L$ bits at the midline, a memory that grows linearly with $L$.

The second example, shown in Fig.~\ref{fig:theory}(b), is a family of states in which the two contributions can be tuned independently. On an open $L\times L$ lattice, we place $K^2$ disjoint crosses, each consisting of a site and its four neighbors, and require the five spins of every cross to have even parity, a constraint of the same type as a Gauss law or a toric-code star. The crosses are arranged in $K$ columns of $K$ crosses each, one of which straddles the vertical midline. We further add $S$ controlled-$Z$ bonds across the midline, away from the crosses. For $K,S\le L/6$~\cite{Supplement}, the state reads
\begin{equation}
 \psi_{K,S}(x)\propto\prod_{c\in\mathcal K}\delta_c(x)\,
 (-1)^{\sum_{(u,v)\in\mathcal S}x_ux_v},
 \label{eq:state}
\end{equation}
where $\mathcal K$ is the set of crosses and $\mathcal S$ the set of bonds, $x_u\in\{0,1\}$, and $\delta_c(x)=1$ if $\sum_{u\in c}x_u$ is even and $\delta_c(x)=0$ otherwise. By Theorem~2, each of the $K$ crosses that straddle the midline contributes one bit to $H_{\rm amp}$, and each bond one bit to $H_{\rm phase}$, so that $H_{\rm amp}=K$ and $H_{\rm phase}=S$~\cite{Supplement}. A network that represents the state must therefore store at least $m=K+S$ bits, $S$ of which are invisible in the Born distribution. For $K,S\propto L$, the required memory grows linearly with $L$, as for the cluster state.

We further show by explicit construction that the bound of Theorem~1 is tight for both examples: standard recurrent networks whose width grows linearly with $L$ represent them with any target fidelity. The construction is given in the End Matter, and we verified all networks numerically, up to $L=48$ for the family and $L=32$ for the cluster state~\cite{Supplement}.

\begin{figure}[t]
 \includegraphics[width=\columnwidth]{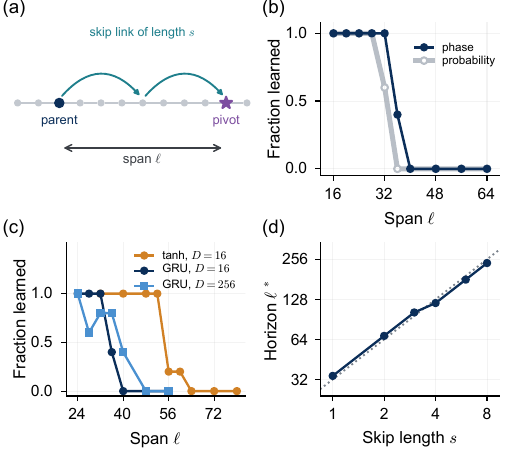}
 \caption{\label{fig:horizon}Learning horizon in the one-dimensional model. (a) A pivot spin carries the phase $\pi x_{\rm parent}$ of a parent placed $\ell$ steps earlier, i.e., a controlled-$Z$ bond of span $\ell$; all other spins are unconstrained. A skip link of length $s$ lets the cell at site $t$ also read the state and spin of site $t-s$. (b) Fraction of five initializations of GRU networks of width 16 that learn the bond (dark), and the same for the constraint stored in the probability of the pivot (gray). (c) Fraction learned for GRU and tanh networks of width 16 and for a GRU network of width 256, with five initializations each. (d) Horizon $\ell^*$ against the skip length $s$ ($s=1$: no link), for GRU networks of width 16 with ten initializations; the dotted line indicates $\ell^*\propto s$.}
\end{figure}

\emph{A learning horizon}---Being able to represent a state does not guarantee that training finds the representation~\cite{Yang2024}. We study this problem in a minimal model, illustrated in Fig.~\ref{fig:horizon}(a): a one-dimensional sequence of spins with uniform probabilities, in which a single pivot spin carries the phase $\pi x_{\rm parent}$ of a parent placed $\ell$ steps earlier, i.e., a single controlled-$Z$ bond of span $\ell$. The memory needed is one bit for every $\ell$, so that the span is the only quantity that changes. The model isolates the elementary unit of both examples above: when a lattice is generated column by column, a bond links two spins $L$ steps apart in the sequence, and a cross extends over $2L$ steps. We train recurrent networks on this state and define the horizon $\ell^*$ as the largest span up to which all initializations learn the constraint~\cite{Supplement}.

Figure~\ref{fig:horizon}(b) shows that GRU networks learn the bond only up to a finite span, $\ell^*\approx32$. Beyond the horizon, training stays on its initial plateau, on which the phase of the pivot is uncorrelated with the parent, although the constraint requires only a single bit of memory. The same happens when the constraint is stored in the probability of the pivot instead of its phase, so that the pivot equals its parent: as shown by the gray curve in Fig.~\ref{fig:horizon}(b), this constraint is lost at the same span. In this model, phases and probabilities are therefore equally hard to learn, and the difficulty comes from the distance alone.

The horizon is not specific to one architecture, nor can it be removed simply by enlarging the network. As shown in Fig.~\ref{fig:horizon}(c), tanh networks have a horizon as well, at a larger span, and a GRU network of width 256, which can store far more than a single bit, fails beyond a span comparable to that of the narrow one. Longer training does not remove the horizon either, since a tenfold increase in the number of updates shifts it only slightly~\cite{Supplement}.

This raises the question of how the horizon can be enlarged efficiently. In a recurrent network, information about the parent reaches the pivot only through $\ell$ successive updates, so that the span is a distance in the computational graph of the network, along which training signals are known to decay~\cite{Bengio1994,Hochreiter1997,Pascanu2013}. The horizon should then correspond to a fixed distance in this graph, and connections that shorten the graph should enlarge it. We test this picture with a single skip link of length $s$: the cell at site $t$ reads, besides the state and spin of site $t-1$, those of site $t-s$, so that the distance from the parent to the pivot drops from $\ell$ to $\ell/s$. Skip and dilated connections of this kind are known to help recurrent networks, including recurrent neural quantum states, with long dependencies~\cite{Lin1996,Zhang2016,Chang2017,HibatAllah2021,Ayub2026}. Here, the minimal model allows us to separate the effect of such connections on learning from their effect on memory. Figure~\ref{fig:horizon}(d) shows that the horizon indeed grows in proportion to $s$ and corresponds to about 30 steps in the computational graph for every $s$. A skip link also increases the memory that the network keeps at a cut, but the comparison with Fig.~\ref{fig:horizon}(c) shows that the larger horizon does not come from this memory, since the network with $s=8$ keeps fewer numbers at a cut than the GRU network of width 256 and yet learns the constraint over a span several times larger. A minor modification of the architecture thus enlarges the horizon by shortening the distance over which the information must be carried through the network.

\begin{figure}[t]
 \includegraphics[width=\columnwidth]{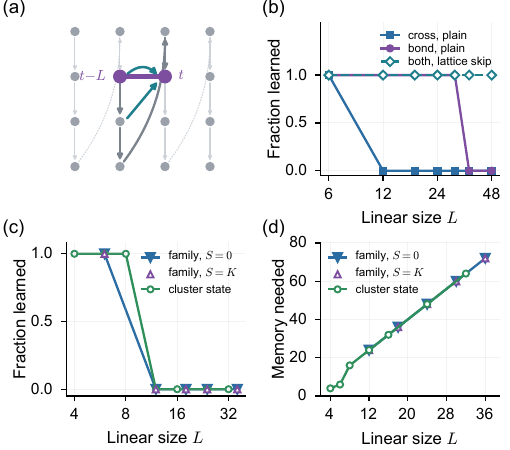}
 \caption{\label{fig:lattice}Learning on two-dimensional lattices. (a) A lattice generated column by column (gray arrows), shown for $L=4$: the two ends of a horizontal bond (purple), $t-L$ and $t$, are $L$ steps apart along the generation path (dark gray), but one step apart along the lattice-skip links (teal), through which site $t$ reads sites $t-L$ and $t-L+1$. (b) One cross and one bond on the same $L\times L$ lattice, one bit of memory each: fraction of three initializations of plain and lattice-skip GRU networks of width 16 that learn them. (c) Plain GRU networks of width $4L$: fraction of three initializations that learn the whole state, for the family with $K=L/6$ without ($S=0$) and with ($S=K$) phase bonds and for the cluster state. (d) Memory at the cut that lattice-skip GRU networks need to learn the three states of (c), $LD_{\min}$, where $D_{\min}$ is the smallest cell width at which at least four of five initializations learn the state.}
\end{figure}

\emph{Two dimensions}---The horizon has a direct consequence for two-dimensional lattices, on which a one-dimensional ordering turns local correlations into nonlocal ones. As illustrated in Fig.~\ref{fig:lattice}(a), when the spins are generated column by column, the two ends of a horizontal bond are $L$ steps apart in the sequence, and the spins of a cross are spread over $2L$ steps. A sequential network must therefore carry local correlations over distances that grow with $L$. We thus expect plain sequential networks to fail once $L$ exceeds their horizon, and skip links of length $L$ to remove this limitation.

To test these predictions, we change only the connections of the network. In a lattice-skip network, the cell at site $t$ reads, besides the state of site $t-1$, the states and spins of sites $t-L$ and $t-L+1$, which are its left and lower-left neighbors on the lattice. Horizontal neighbors are then one step apart in the network, and every spin of a cross is at most two steps away from the site where the cross closes~\cite{Supplement}.

We first place a single cross and a single bond on the lattice, so that the memory is one bit for each of them at every $L$ while their spans, $2L$ and $L$, grow. Figure~\ref{fig:lattice}(b) shows that plain GRU networks fail to learn either constraint beyond a finite size, whereas lattice-skip networks learn both at every $L$. The sizes at which the two constraints are lost agree with those predicted from the horizon in one dimension~\cite{Supplement}. We then turn to the two examples, in which both the memory and the distances grow with $L$. The cluster state and the family with $S=0$ and with $S=K$ cover the cases in which the memory comes only from the phases, only from the probabilities, and from both. Figure~\ref{fig:lattice}(c) shows that plain GRU networks of width $4L$, several times the required memory, fail to learn any of the three states for $L\ge12$. Lattice-skip networks, in contrast, learn all three states at every size we tested. To determine how much memory learning requires, we reduce the cell width of the lattice-skip networks until training fails. The smallest width at which the states are still learned is $D_{\min}=2$ for $L\ge8$. The network then keeps the last $L$ states at a cut, so that, as shown in Fig.~\ref{fig:lattice}(d), the memory needed for learning, $LD_{\min}=2L$ numbers, grows linearly with $L$. Therefore, once the skip links bring the correlated spins within the horizon, the two examples become learnable as well as representable, and the memory that learning requires grows with $L$ in the same way as the information that crosses the cut.

\emph{Discussion}---Our results shed light on why sign structures are often difficult for NQS. Phases affect representation and learning in different ways. For representation, they can increase the memory that a network requires. For learning, a phase correlation is not intrinsically harder than a probability correlation, as the two are lost at the same horizon in our minimal model. If sign structures are hard to learn, the reason should therefore lie in the structure of the correlations they encode. Correlations of higher order appear to be harder to learn, since the horizon for a parity of several spins is shorter than for a single bit, both in one dimension and on the lattice~\cite{Supplement}. The sign structures of frustrated magnets have indeed been found to be dominated by high-order terms~\cite{Schurov2025}, which may explain why they are difficult to learn, and architectures whose connections bring the relevant spins within the horizon are natural candidates for tackling them.

Our work also suggests a natural direction for future investigation. The learning horizon is so far an empirical quantity. We have found that it depends on the order and the number of the constraints that a network has to learn~\cite{Supplement}, but a quantitative theory of the horizon is still lacking. Such a theory would allow one to predict from the architecture alone which correlations a network can learn, and thus to design architectures for a given class of states.

\begin{acknowledgments}
\emph{Acknowledgments}---This work is supported by the Natural Science Foundation of China through Grant No.~12350404, the Quantum Science and Technology-National Science and Technology Major Project through Grant No.~2021ZD0302600, the Science and Technology Commission of Shanghai Municipality under Grants No.~23JC1400600 and No.~24LZ1400100, and it is sponsored by the ``Shuguang Program'' supported by the Shanghai Education Development Foundation and Shanghai Municipal Education Commission.
\end{acknowledgments}

\section*{End Matter}

\emph{Explicit networks}---Here we construct standard autoregressive networks that represent the two examples of the main text at the minimal memory.

\textit{Proposition.} For every $K$ and $S$, standard tanh and gated recurrent unit (GRU) networks and LSTM networks with $D=m+1$ represent $\psi_{K,S}$ with any target fidelity. Tanh, GRU, and LSTM networks with $D=L$ represent the $L\times L$ cluster state with any target fidelity.

An autoregressive network writes the wave function as
\begin{equation}
 \psi(x)=\prod_{t=1}^N\sqrt{p_t^{x_t}(1-p_t)^{1-x_t}}\;e^{i\varphi_tx_t},
 \label{eq:autoregressive}
\end{equation}
where $p_t$ is the probability that $x_t=1$ and $\varphi_t$ the phase attached to $x_t=1$, given the earlier spins. We first construct tanh recurrent networks and then extend the construction to GRU and LSTM networks. A tanh recurrent network carries a hidden state $h_t\in\mathbb R^D$ with components $h_{t,j}$. At site $t$, it computes $p_t$ and $\varphi_t$ from $h_{t-1}$, which depends only on $x_1,\ldots,x_{t-1}$,
\begin{equation}
 p_t=\sigma(a_t\cdot h_{t-1}+\alpha_t),\qquad
 \varphi_t=c_t\cdot h_{t-1}+\gamma_t,
 \label{eq:readout}
\end{equation}
with $\sigma$ the logistic function, and then reads $x_t$ and updates every component,
\begin{equation}
 h_{t,j}=\tanh\Bigl(\sum_kW_{t,jk}h_{t-1,k}+v_{t,j}x_t+\beta_{t,j}\Bigr).
 \label{eq:cell}
\end{equation}
As for the networks trained in the main text, every site has its own parameters. A construction is a choice of $a_t$, $\alpha_t$, $c_t$, $\gamma_t$, $W_t$, $v_t$, and $\beta_t$ for which Eq.~\eqref{eq:autoregressive} reproduces the target state.

The construction rests on a simple observation. To generate the spins in order, a network has to keep only those bits of the past on which later spins depend: for the cluster state the last $L$ spins, and for the family the parity of every open cross and the first spin of every open bond. It changes these bits in a few elementary ways: a new spin is written into a register, a register keeps or copies a bit, it is released when no longer needed, and, for the crosses, a parity is updated. We therefore let every component of $h_t$ act as one register and show that the update~\eqref{eq:cell} performs each of these elementary operations. The networks for the two examples then follow by specifying, site by site, which operation every component performs and how the readout~\eqref{eq:readout} turns the stored bits into $p_t$ and $\varphi_t$.

\emph{Registers}---We take all nonzero parameters of the update proportional to a large gain $g\gg1$. The tanh in Eq.~\eqref{eq:cell} then acts as a switch: $h_{t,j}\approx+1$ if its argument is positive and $h_{t,j}\approx-1$ if it is negative. We use these two values to store the bits 1 and 0, $q_{t,j}=(1+h_{t,j})/2$. Since the argument is an affine function of the old components and of $x_t$, three operations are immediate. To write the new spin into component $j$, we set $v_{t,j}=g$ and $\beta_{t,j}=-g/2$, so that the argument $g(x_t-\tfrac12)$ is positive for $x_t=1$ and negative for $x_t=0$, and $h_{t,j}\approx2x_t-1$. To copy component $k$, we set $W_{t,jk}=g/2$, so that the argument is $gh_{t-1,k}/2$ and $h_{t,j}\approx h_{t-1,k}$; for $k=j$, the component keeps its bit. To release the component, we set $\beta_{t,j}=-g/2$, so that $h_{t,j}\approx-1$. In all three cases, the argument of the tanh in Eq.~\eqref{eq:cell} equals either $+g/2$ or $-g/2$, so that $h_{t,j}$ deviates from $\pm1$ by at most $2e^{-g}$.

\emph{Cluster state}---Component $j=0,\ldots,L-1$ holds $x_{t-j}$ after site $t$: component 0 writes the new spin, and component $j\ge1$ copies component $j-1$. At site $t$, component 0 of $h_{t-1}$ thus holds the upper neighbor $x_{t-1}$ and component $L-1$ the left neighbor $x_{t-L}$. The readout $c_{t,0}=c_{t,L-1}=\pi/2$ and $\gamma_t=\pi$ gives $\varphi_t=\pi(q_{t-1,0}+q_{t-1,L-1})$, and $a_t=0$, $\alpha_t=0$ give $p_t=1/2$. For spins in the first row or column, which have no upper or left neighbor, the corresponding entry of $c_t$ and its contribution $\pi/2$ to $\gamma_t$ are set to zero. This network has $D=L$.

\emph{The states $\psi_{K,S}$}---One component is assigned to every open constraint. For a bond $(u,v)$, component $j$ writes $x_u$ at site $u$, keeps it, and is released after site $v$. At site $v$, the readout $c_{v,j}=\pi/2$ and $\gamma_v=\pi/2$ gives $\varphi_v=\pi q_{v-1,j}=\pi x_u$, and hence the sign $(-1)^{x_ux_v}$. For a cross, component $j$ stores the parity of the spins of the cross generated so far: it writes the first spin and updates the parity at the following ones, as described below. At the last spin $x_t$ of the cross, the readout $a_{t,j}=G$ with a large gain $G$ gives $p_t=\sigma(Gh_{t-1,j})$, which approaches the stored parity $q_{t-1,j}$, so that $x_t$ equals this parity and the cross is even; the component is then released. All other spins have $p_t=1/2$ and $\varphi_t=0$.

\emph{Parity update}---The last elementary operation is the update of the parity of a cross. A single switch cannot store the new parity $q\oplus x_t$, with $q=q_{t-1,j}$, because no affine function of $q$ and $x_t$ is positive exactly when $q\oplus x_t=1$. The parity can nevertheless be stored in two components, by updating component $j$ together with a second component $s$ as
\begin{align}
 h_{t,j}&=\tanh[g(q-x_t-\tfrac12)],\nonumber\\
 h_{t,s}&=\tanh[g(x_t-q-\tfrac12)],
 \label{eq:maps}
\end{align}
i.e., $W_{t,jj}=g/2$, $v_{t,j}=-g$ and $W_{t,sj}=-g/2$, $v_{t,s}=g$, $\beta_{t,s}=-g$. Component $j$ stores 1 only for $(q,x_t)=(1,0)$, component $s$ only for $(0,1)$, so that $q\oplus x_t=q_{t,j}+q_{t,s}$. Since this sum is affine in the components, the next operation on the cross can read it directly, whether it updates the parity again, folds it back into component $j$, or closes the cross. Since one spin enters per step and the crosses are disjoint, at most one parity is updated at a time, so that a single component $s$ is shared by all crosses. This network has $D=m+1$.

\emph{GRU and LSTM networks}---The construction carries over to gated cells. A GRU updates its hidden state as $h_t=(1-z_t)\odot n_t+z_t\odot h_{t-1}$, with the candidate $n_t=\tanh[v_tx_t+\beta_t+r_t\odot(W_th_{t-1})]$ and update and reset gates $z_t,r_t\in(0,1)$. An update-gate bias $-g$ gives $z_t\approx0$, and zero reset-gate parameters fix $r_t=1/2$, so that the GRU follows Eq.~\eqref{eq:cell} once $W_t$ is doubled. An LSTM carries a cell state in addition to the hidden state, $c_t=f_t\odot c_{t-1}+i_t\odot\tanh(W_th_{t-1}+v_tx_t+\beta_t)$ and $h_t=o_t\odot\tanh c_t$, with forget, input, and output gates $f_t,i_t,o_t\in(0,1)$. Gate biases $-g$, $+g$, and $+g$ give $f_t\approx0$ and $i_t\approx o_t\approx1$, so that $c_t$ follows Eq.~\eqref{eq:cell}. The hidden state $h_t=\tanh c_t$ then carries the same bits with the values $\pm\tanh1$ instead of $\pm1$, and dividing all weights that read $h_{t-1}$ by $\tanh1$ restores the construction. All three cells thus have the same width, $D=m+1$ for the states $\psi_{K,S}$ and $D=L$ for the cluster state.

\emph{Accuracy}---We prove in the Supplemental Material that, because every component is driven back to $\pm1$ at every step, errors do not accumulate along the sequence, so that gains $g$ and $G$ that grow only logarithmically with $N$ suffice for any target fidelity, for all three cells and both examples~\cite{Supplement}. We further verified the constructions numerically: implemented in the same model code that we use for training, the networks reach the target fidelity up to $L=48$ for the states $\psi_{K,S}$ and $L=32$ for the cluster state~\cite{Supplement}. For both examples, standard tanh, GRU, and LSTM networks thus represent the target with a width linear in $L$, which shows that the bound of Theorem~1 is tight.
\end{document}


\title{Supplemental Material for ``Memory requirements and learning horizons in autoregressive neural quantum states''}
\author{Dongheng Qian}
\thanks{dhqian2022@gmail.com}
\affiliation{State Key Laboratory of Surface Physics and Department of Physics, Fudan University, Shanghai 200433, China}
\affiliation{Shanghai Research Center for Quantum Sciences, Shanghai 201315, China}
\affiliation{Shanghai Artificial Intelligence Laboratory, Shanghai 200232, China}
\author{Jing Wang}
\thanks{wjingphys@fudan.edu.cn}
\affiliation{State Key Laboratory of Surface Physics and Department of Physics, Fudan University, Shanghai 200433, China}
\affiliation{Shanghai Research Center for Quantum Sciences, Shanghai 201315, China}
\affiliation{Institute for Nanoelectronic Devices and Quantum Computing, Fudan University, Shanghai 200433, China}
\affiliation{Hefei National Laboratory, Hefei 230088, China}
\maketitle
\setcounter{secnumdepth}{2}
\renewcommand{\thesection}{S\arabic{section}}

\makeatletter
\renewcommand\l@section{\@dottedtocline{1}{0pt}{2.8em}}
\renewcommand\l@subsection{\@dottedtocline{2}{2.8em}{2.8em}}
\makeatother
\setcounter{tocdepth}{1}
\tableofcontents

\section{Information at a cut and the memory bound}\label{sec:theorem1}
In this section, we elaborate on Theorem~1 of the main text. We define the quantities that enter it in detail, present its proof, show why it directly generalizes the scaling law of Ref.~\cite{Lu2026}, and extend it to approximate representations. Throughout, logarithms are to base two.

\subsection{Definitions}
We consider a normalized state $\psi(x)$ of $N$ spins, $x\in\{0,1\}^N$, in a fixed product basis and with the spins generated in a fixed order. A cut after the first $n$ spins divides them into the set $A$ of spins before the cut and the set $B$ of spins after it, and we write $x=(a,b)$ with $a\in\{0,1\}^n$ and $b\in\{0,1\}^{N-n}$. A prefix $a$ with nonzero probability $P(a)=\sum_b|\psi(a,b)|^2$ defines the conditional state and the conditional distribution of the spins after the cut,
\begin{equation}
 |\psi_a\rangle=P(a)^{-1/2}\sum_b\psi(a,b)|b\rangle,\qquad
 p(b|a)=|\psi(a,b)|^2/P(a).
 \label{eq:conditional}
\end{equation}
We group the prefixes into classes $k$ with the same conditional state, up to a global phase, and denote by $k(a)$ the class of $a$, by $|\phi_k\rangle$ the common conditional state, and by $w_k=\sum_{a:k(a)=k}P(a)$ the class probability. Grouping the prefixes instead by their conditional distribution gives classes $\ell(a)$ with probabilities $v_\ell$. The two entropies of the main text are
\begin{equation}
 H=-\sum_kw_k\log_2w_k,\qquad H_{\rm amp}=-\sum_\ell v_\ell\log_2v_\ell .
 \label{eq:entropies}
\end{equation}
Since $p(b|a)$ is determined by $|\psi_a\rangle$, every class $k$ lies inside a single class $\ell$, and grouping the terms of $H$ by $\ell$ gives
\begin{equation}
 H=H_{\rm amp}+H_{\rm phase},\qquad
 H_{\rm phase}=-\sum_\ell v_\ell\sum_{k\subset\ell}\frac{w_k}{v_\ell}
 \log_2\frac{w_k}{v_\ell}\ge0 .
 \label{eq:split}
\end{equation}
The phase contribution is thus the average entropy of the conditional states that share a conditional distribution. Since the classes $\ell$ are defined by $|\psi(x)|$ alone, $H_{\rm amp}$ depends only on the amplitudes; it is the statistical complexity of the Born distribution read as a sequential process~\cite{CrutchfieldYoung1989,ShaliziCrutchfield2001}. For nonnegative wave functions, $\langle b|\psi_a\rangle=p(b|a)^{1/2}$ is determined by the conditional distribution, every class $\ell$ contains a single class $k$, and $H_{\rm phase}=0$.

\subsection{Memory and the proof of Theorem~1}
An autoregressive network computes, at every site $t$, the probability $p_t$ that $x_t=1$ and the phase $\varphi_t$ attached to $x_t=1$ from what it has stored about $x_1,\ldots,x_{t-1}$. Its memory at the cut is everything it passes on from site $n$ to the later sites: the $D$ hidden units of a tanh or GRU network, the $D$ hidden and $D$ cell units of an LSTM network, and the keys and values cached at all $n$ earlier positions of a transformer. The parameters of the network, including their dependence on the site, are fixed and do not depend on the prefix, so they are not part of the memory. We denote by $Q$ the number of bits the memory can hold, so that it takes at most $2^Q$ values. If every stored number has $\nu$ bits, $Q=\nu D$ for tanh and GRU networks and $Q=2\nu D$ for LSTM networks, whereas for a transformer of fixed width $Q$ grows linearly with $n$.

\textit{Proof of Theorem~1.} All later conditional probabilities and phases are computed from the memory and the later spins alone. Two prefixes with the same memory value therefore lead to the same conditional state up to a global phase and belong to the same class $k$. The number $n_k$ of classes is thus at most $2^Q$, and since an entropy cannot exceed the logarithm of the number of outcomes,
\begin{equation}
 Q\ge\log_2n_k\ge H=H_{\rm amp}+H_{\rm phase}. \qquad\square
\end{equation}
The count $\log_2n_k$ is the worst-case requirement of exact representation and can exceed $H$; we use $H$ because only the entropy splits into an amplitude and a phase contribution.

Theorem~1 directly generalizes the scaling law of Ref.~\cite{Lu2026}, which bounds the memory of autoregressive networks by the mutual information $I(A{:}B)$ between $a$ and $b$ under the Born distribution $|\psi(a,b)|^2$. Since $\ell(a)$ is a function of $a$, and $p(b|a)$ depends on $a$ only through $\ell(a)$, the variables $a\to\ell(a)\to b$ form a Markov chain, and the data-processing inequality applies in both directions,
\begin{equation}
 I(A{:}B)=I(\ell{:}B)\le H(\ell)=H_{\rm amp}.
\end{equation}
Theorem~1 thus contains the bound of Ref.~\cite{Lu2026}, $Q\ge H\ge H_{\rm amp}\ge I(A{:}B)$, and adds the phase contribution $H_{\rm phase}$, which no quantity of the Born distribution can detect.

\subsection{Approximate representations}
Theorem~1 concerns exact representations. Suppose instead that a network with memory $Q$ represents a state $\psi_{\rm net}$ that approximates the target $\psi$ with fidelity $F=|\langle\psi|\psi_{\rm net}\rangle|^2$. We bound $Q$ in three steps.

First, $\psi_{\rm net}$ has Schmidt rank at most $2^Q$ across the cut. As in the proof of Theorem~1, prefixes with the same memory value have conditional states that differ at most by a global phase, so the rows $\psi_{\rm net}(a,\cdot)$ of the amplitude matrix take at most $2^Q$ directions~\cite{Schon2005}.

Second, let $\lambda_1\ge\lambda_2\ge\cdots$ be the squared Schmidt coefficients of the target, that is, the eigenvalues of the reduced state $\rho_B=\sum_aP(a)|\psi_a\rangle\langle\psi_a|$ of the spins after the cut. The largest fidelity of $\psi$ with any state of Schmidt rank at most $r$ is $\sum_{j\le r}\lambda_j$, attained by the normalized truncation of the Schmidt decomposition. Hence $F\le\sum_{j\le2^Q}\lambda_j$.

Third, the Cauchy--Schwarz inequality gives
\begin{equation}
 \sum_{j\le r}\lambda_j\le\Bigl(r\sum_j\lambda_j^2\Bigr)^{1/2}=(r\Tr\rho_B^2)^{1/2}.
\end{equation}
With $r=2^Q$, the three steps combine to
\begin{equation}
 Q\ge S_2-2\log_2(1/F),\qquad S_2=-\log_2\Tr\rho_B^2,
 \label{eq:fixedF}
\end{equation}
which holds for every state and allows for errors in both amplitudes and phases.

The Rényi entropy $S_2$ is in general smaller than $H$. Since $\rho_B=\sum_kw_k|\phi_k\rangle\langle\phi_k|$ and the entropy of a mixture of pure states cannot exceed the entropy of the mixing distribution, $S_2\le S(\rho_B)\le H$. For stabilizer states, the conditional states $|\phi_k\rangle$ are mutually orthogonal and equally likely (Sec.~\ref{sec:theorem2}), so that $\rho_B$ has a flat spectrum and $S_2=S(\rho_B)=H$. Equation~\eqref{eq:fixedF} then becomes
\begin{equation}
 Q\ge H-2\log_2(1/F),
\end{equation}
and a finite infidelity lowers the requirement of Theorem~1 only by a constant.

\subsection{\texorpdfstring{Memory beyond entanglement}{Memory beyond entanglement}}\label{sec:beyond}
For stabilizer states, $H$ equals the entanglement entropy $S(\rho_B)$ of the cut (Sec.~\ref{sec:theorem2}). In general, $H$ can be much larger, as the following example shows. Consider $2n$ spins, the first $n$ in the state $|+\rangle$ and the last $n$ in the W state $|W_n\rangle=n^{-1/2}\sum_j|j\rangle$, where $|j\rangle$ has a single spin in state 1, at site $j$. A controlled-$Z$ gate between spin $j$ of the first group and spin $j$ of the second group gives
\begin{equation}
 |\Psi\rangle=2^{-n/2}\sum_a|a\rangle|\psi_a\rangle,\qquad
 |\psi_a\rangle=n^{-1/2}\sum_{j=1}^n(-1)^{a_j}|j\rangle .
 \label{eq:ladder}
\end{equation}
We generate all spins of the first group before those of the second group and consider the cut between the two groups. At this cut, every prefix $a$ has the same conditional distribution, uniform on the $n$ states $|j\rangle$, so that $H_{\rm amp}=0$. Flipping all spins of the prefix only changes the overall sign of $|\psi_a\rangle$, whereas any other change alters its relative signs. The $2^n$ prefixes thus fall into $2^{n-1}$ equally likely pairs, each with its own conditional state, so that $H=H_{\rm phase}=n-1$. The reduced state, in contrast, is $\rho_B=I_n/n$ on the subspace spanned by the states $|j\rangle$, since the average of $(-1)^{a_j+a_k}$ over the prefixes vanishes for $j\ne k$, so that $S(\rho_B)=S_2=\log_2n$. Although the entanglement of the cut grows only as $\log_2n$, an exact representation of this state thus requires a memory, and hence a network width, that grows linearly with $n$.

The separation persists for approximate representations. That is, even an approximate representation of the state~\eqref{eq:ladder} with a fixed fidelity requires a memory linear in $n$. Let a network with memory $Q$ represent a state $\Phi$ with fidelity $F=|\langle\Psi|\Phi\rangle|^2$. As in the proof of Theorem~1, the conditional state of the network after the prefix $a$ is one of at most $2^Q$ states $|\phi_m\rangle$, selected by the memory value $m(a)$, so that $|\Phi\rangle=\sum_aP(a)^{1/2}e^{i\theta(a)}|a\rangle|\phi_{m(a)}\rangle$. The Cauchy--Schwarz inequality gives
\begin{equation}
 F\le2^{-n}\sum_a|\langle\psi_a|\phi_{m(a)}\rangle|^2\le\mathbb E_a\max_m|\langle\psi_a|\phi_m\rangle|^2 ,
\end{equation}
where $\mathbb E_a$ denotes the average over the $2^n$ prefixes. For a fixed state $|\phi\rangle$ with components $c_j=\langle j|\phi\rangle$, the overlap $\langle\psi_a|\phi\rangle=n^{-1/2}\sum_j(-1)^{a_j}c_j$ is a sum of independent random signs. Hoeffding's inequality, applied to its real and imaginary parts, gives $P_a(|\langle\psi_a|\phi\rangle|^2\ge u)\le4e^{-nu/2}$. Since $|\langle\psi_a|\phi_m\rangle|^2\le1$, a union bound over the $2^Q$ states yields $F\le u+2^{Q+2}e^{-nu/2}$ for every $u$, and the choice $u=(2/n)\ln(2^{Q+3}/F)$ gives
\begin{equation}
 Q\ge\frac{nF}{4\ln2}-\log_2\frac1F-3 .
 \label{eq:ladderF}
\end{equation}
A fixed fidelity therefore requires a memory linear in $n$, whereas the bound of Eq.~\eqref{eq:fixedF} grows only as $\log_2n$. The additional memory required by this state comes entirely from its phases and is visible neither in the Born distribution nor in the entanglement of the cut.

\section{Proof of Theorem 2}\label{sec:theorem2}
In this section, we state Theorem~2 of the main text in full and prove it. All arithmetic on spin configurations is modulo 2.

Consider a stabilizer state of the form of Eq.~(4) of the main text, $\psi(x)\propto\delta_{Mx,s}(-1)^{\sum_{u<v}\Gamma_{uv}x_ux_v}$. The single-spin phases that a general stabilizer state may carry in addition~\cite{DehaeneDeMoor2003} leave $H$, $H_{\rm amp}$, and $H_{\rm phase}$ unchanged, because they multiply the conditional states by global phases or act on all of them by the same unitary. A cut separates the spins before it, $A$, from those after it, $B$ (Sec.~\ref{sec:theorem1}). We split the check matrix into the columns that act on the two sides, $M=(M_A,M_B)$, so that the checks read $M_Aa+M_Bb=s$, and denote by $C$ the block of $\Gamma$ with $C_{uv}=1$ if a bond connects $u\in A$ with $v\in B$. A flip $f$ of the spins before the cut, $a\to a+f$, leaves every check unchanged if $M_Af=0$; such flips form the kernel of $M_A$, and we collect a basis of it in the columns of a matrix $Z_A$. The matrix $Z_B$ is defined in the same way for the spins after the cut.

\textit{Theorem~2.} The amplitude and phase contributions are
\begin{equation}
 H_{\rm amp}=r_{\rm amp}=\rank M_A+\rank M_B-\rank M,\qquad
 H_{\rm phase}=r_{\rm phase}=\rank(Z_A^TCZ_B).
 \label{eq:ranks}
\end{equation}
Moreover, all conditional states are mutually orthogonal and equally likely, so that the reduced state $\rho_B$ has a flat spectrum and $S(\rho_B)=H=r_{\rm amp}+r_{\rm phase}$.

\textit{Proof.} The state is uniform in modulus on the configurations that satisfy the checks. Splitting the bonds into those within $A$, within $B$, and across the cut, its sign is $(-1)^{q_A(a)+q_B(b)+a^TCb}$, where $q_A$ and $q_B$ collect the bonds within each side. For a given prefix $a$, the spins after the cut must satisfy $M_Bb=\sigma(a)$ with $\sigma(a)=s+M_Aa$, which we call the syndrome of $a$. A prefix is allowed if this equation has a solution, i.e., if $\sigma(a)$ lies in the image of $M_B$. The solutions then form the set $b_0(a)+\ker M_B$, which contains $2^{\dim\ker M_B}$ configurations independently of $a$. Every allowed prefix therefore has the same probability.

Consider first the amplitude contribution. The conditional distribution of an allowed prefix is uniform on the solutions of $M_Bb=\sigma(a)$, so two prefixes have the same conditional distribution if and only if they have the same syndrome. The syndromes that occur form the set $(s+\operatorname{im}M_A)\cap\operatorname{im}M_B$, a shifted copy of the subspace $\operatorname{im}M_A\cap\operatorname{im}M_B$, which has dimension
\begin{equation}
 \dim(\operatorname{im}M_A\cap\operatorname{im}M_B)
 =\rank M_A+\rank M_B-\rank M=r_{\rm amp}
\end{equation}
and thus contains $2^{r_{\rm amp}}$ syndromes. Every syndrome is the image of equally many allowed prefixes, the prefixes that differ by flips in $\ker M_A$, and is thus equally likely, so that $H_{\rm amp}=r_{\rm amp}$. This is the stabilizer formula of Ref.~\cite{Lu2026}, which coincides with $I(A{:}B)$.

For the phase contribution, note that two allowed prefixes $a$ and $a'$ have the same syndrome if and only if they differ by a flip $a'=a+Z_Au$ that leaves every check unchanged. On their common support, $b=b_0+Z_Bv$, the ratio of their amplitudes is
\begin{equation}
 \frac{\psi(a',b)}{\psi(a,b)}=(-1)^{q_A(a')+q_A(a)+u^TZ_A^TCb_0}\,
 (-1)^{u^TZ_A^TCZ_Bv}.
\end{equation}
The first factor does not depend on $b$ and is a global phase. The two conditional states are therefore equal, up to a global phase, if and only if the sign pattern $(-1)^{u^TRv}$ with $R=Z_A^TCZ_B$ is constant in $v$, that is, if $u^TR=0$. Within each syndrome, the conditional states are thus labeled by $u^TR$, which takes $2^{\rank R}$ values, each for equally many prefixes. Hence $H_{\rm phase}=\rank R=r_{\rm phase}$.

Finally, conditional states with different syndromes have disjoint supports. Conditional states with the same syndrome differ by sign patterns $(-1)^{c\cdot v}$ with different $c$, which are orthogonal under the uniform sum over $v$. All $2^{r_{\rm amp}+r_{\rm phase}}$ conditional states are therefore mutually orthogonal and equally likely, so that $\rho_B=\sum_kw_k|\phi_k\rangle\langle\phi_k|$ has a flat spectrum and $S(\rho_B)=H=r_{\rm amp}+r_{\rm phase}$.\hfill$\square$

\section{The two examples and their explicit networks}\label{sec:compile}
In this section, we define the states $\psi_{K,S}$ precisely and derive their memory at every cut, prove that the recurrent networks of the End Matter represent both examples with any target fidelity, and verify them numerically.

\subsection{The states $\psi_{K,S}$}\label{sec:states}
We label the sites of the open $L\times L$ lattice by their column $c$ and row $r$, $c,r\in\{0,\ldots,L-1\}$, and generate them column by column, $t=cL+r$, with $L$ a multiple of six and $K,S\le L/6$. For $K=L/6$, which we use in most numerical experiments, the cross centers form a regular grid with spacing six, at the rows $6i+1$ and the columns $6i'+3$, except that the column of centers nearest to the middle is moved to $c=L/2$; for $L=24$, for instance, the center columns are 3, 12, 15, and 21. The $K$ crosses centered at $c=L/2$ have their left arms in column $L/2-1$ and straddle the midline between columns $L/2-1$ and $L/2$. For $K<L/6$, the $K$ columns and $K$ rows of centers are spread evenly in the same way: the center columns are three times the integers nearest to $(2i+1)L/(6K)$, $i=0,\ldots,K-1$, with the one nearest to $L/6$ replaced by $L/6$, and the center rows are $r_i=6\lfloor(2i+1)L/(12K)\rfloor+1$. Each cross consists of its center and its four neighbors. The $S$ bonds connect $(L/2-1,z_i)$ with $(L/2,z_i)$, where $z_i=6\lfloor(2i+1)L/(12S)\rfloor+4$, $i=0,\ldots,S-1$, which places them between the crosses and keeps them disjoint from each other and from the crosses. The $K^2$ checks admit $2^{N-K^2}$ configurations, which fixes the normalization $\psi_{K,S}(x)=2^{-(N-K^2)/2}\prod_{c\in\mathcal K}\delta_c(x)(-1)^{\sum_{(u,v)\in\mathcal S}x_ux_v}$.

In the column-major order, a cross is open at the cuts between its left arm in column $c-1$ and its right arm in column $c+1$, an interval of $2L$ sites, and a bond is open at the $L$ cuts between its endpoints. By Theorem~2, every open cross contributes one bit to $H_{\rm amp}$, as an independent check that involves spins on both sides of the cut, and every open bond contributes one bit to $H_{\rm phase}$, since the bonds are disjoint from the checks. Crosses whose centers lie in different columns are open at disjoint sets of cuts, because their center columns differ by at least three. At most $K$ crosses are therefore open at any cut, and the bonds are open only around the midline. Both contributions are largest at the midline, where all $K$ crosses of column $L/2$ and all $S$ bonds are open,
\begin{equation}
 H_{\rm amp}=K,\qquad H_{\rm phase}=S,\qquad m=H=K+S.
\end{equation}

\subsection{Accuracy of the recurrent networks}
The networks of the End Matter are exact only in the limit of infinite gains, in which every tanh saturates at $\pm1$ and the closing spins of the crosses are deterministic. At finite gains every step introduces a small error, which might accumulate along the sequence. We show that finite gains $g$ in the update and $G$ in the probability readout suffice for any target fidelity $1/2<\tau<1$, and that they grow only logarithmically with $N$. We use the notation of the End Matter and define
\begin{equation}
 \delta=\arccos(\tau^{1/4}),\qquad
 \epsilon=\min\{1/8,\delta/(2\pi N)\},\qquad
 g=2\ln(16/\epsilon).
\end{equation}

We first show that the errors of the hidden state do not accumulate. Suppose that before some site every component lies within $\epsilon$ of its ideal value $\pm1$. Every stored bit $q=(1+h)/2$, and every parity $q=1+(h_j+h_s)/2$ stored in a pair of components during an update, is then decoded within $\epsilon$ of its value. The argument of every tanh in the update is $g(y-\tfrac12)$, where $y$ is one of $0$, $x_t$, $q$, $q-x_t$, or $x_t-q$ and ideally equals 0 or 1. Its magnitude is therefore at least $g(\tfrac12-\epsilon)\ge3g/8$, and the new component lies within $d=2e^{-3g/4}\le\epsilon$ of $\pm1$. Every step thus restores the deviation to below $\epsilon$, independently of the length of the sequence. The gates of the GRU and the LSTM add only corrections of order $e^{-g}$, which leave this conclusion unchanged, as we show at the end of this subsection.

The errors of the outputs then remain small. At the last spin of each of the $C=K^2$ crosses, the probability $p_t=\sigma[G(2q-1)]$ with
\begin{equation}
 G=\frac{\operatorname{logit}(\tau^{1/(2C)})}{1-2\epsilon}
\end{equation}
assigns the correct value a probability of at least $\tau^{1/(2C)}$. All other probabilities are exactly $1/2$, so that the amplitude fidelity is at least $\sqrt\tau$. Every phase reads at most two stored bits and errs by at most $2\pi\epsilon$, so that the total phase error over the $N$ sites is at most $2\pi N\epsilon\le\delta$. Together,
\begin{equation}
 F\ge\sqrt\tau\cos^2\delta=\tau.
\end{equation}
For the cluster state, all probabilities are exactly $1/2$, only the phase error enters, and $F\ge\cos^2\delta$; we use $\delta=0.05$, which guarantees $F\ge0.997$. Since $\epsilon\propto1/N$, the gain $g$ grows logarithmically with $N$, and $G$ grows logarithmically with the number of crosses. A finite increase of the gains thus keeps the networks accurate on arbitrarily long sequences, without additional hidden units. The proofs concern real arithmetic; floating-point implementations are checked numerically below.

It remains to bound the gate corrections. In the GRU, the update gate $\sigma(-g)\le e^{-g}$ mixes in at most $2e^{-g}$ of the old state, so that the deviation stays below $d+2e^{-g}\le\epsilon$. In the LSTM, the gate biases $-g$, $g$, and $g$ give $f\le e^{-g}$ and $1-i,\,1-o\le e^{-g}$, and the weights that read the hidden state act on $\hat h=h/\tanh1$. If every component of $\hat h$ is within $\epsilon$ of $\pm1$, the candidate is within $d$ of its value $s=\pm1$, and by induction $|c|\le1+2e^{-g}$, so that the cell state $c'=fc+i\tanh(\cdot)$ lies within $d+3e^{-g}$ of $s$. Since $\tanh$ is 1-Lipschitz, $h'=o\tanh c'$ lies within $d+4e^{-g}$ of $s\tanh1$, and $\hat h'$ within $(d+4e^{-g})/\tanh1\le0.02\,\epsilon$ of $s$.

\subsection{Numerical verification}
We implemented all networks in the same model code that we use for training, in which the readouts are one-hidden-layer ReLU heads; on the stored bits, a ReLU unit $\max(q,0)=q$ realizes the linear readouts of the End Matter. For the states $\psi_{K,S}$, we evaluated tanh, GRU, and LSTM networks with $D=m+1$ for $L=12$, 24, 36, and 48 with $(K,S)=(L/6,0)$, $(L/6,L/6)$, and $(2,L/6)$, in float32 and float64, on 512 independent target samples each. For the target $\tau=0.95$, all 72 cases give $F=0.9747$, with phase errors below $6\times10^{-7}$ in float32 and $10^{-9}$ in float64. At $L=48$ and $K=S=8$, the targets $\tau=0.99$ and $0.999$ yield $F=0.99499$ and $0.99950$ with $g=30.0$ and $32.3$ for GRU and LSTM networks. For the cluster state, we evaluated tanh, GRU, and LSTM networks with $D=L$ for $L=4$, 6, 8, 12, 16, 24, and 32 on 1024 uniform samples in float32 and float64. All 42 cases give $F=1$ to eight digits, with phase errors below $2\times10^{-7}$ in float32 and $2\times10^{-8}$ in float64.

\section{Networks and training}\label{sec:training}
In this section, we describe the networks and the training procedure common to all learning experiments of the main text.

The networks are recurrent, with a hidden state $h_t$ of width $D$ that depends only on the earlier spins $x_{<t}$. From $h_t$, a head with one hidden layer of 128 ReLU units gives the conditional probability $q_\theta(x_t|x_{<t})$, and a second head of the same form gives the phase $\varphi_t$, so that
\begin{equation}
 \psi_\theta(x)=\prod_t
 \sqrt{q_\theta(x_t|x_{<t})}\exp[i x_t\varphi_t(x_{<t})].
\end{equation}
The parameters are site dependent. GRU cells use the default initialization of Flax, and tanh cells an identity initialization of the recurrent weights. Where the target has a conditional probability of $1/2$, the probability output is fixed at this value, and the phase output is nonzero only at sites that carry a phase in the target. Parameters are stored in single precision, and losses and overlaps are accumulated in double precision.

Unless stated otherwise, the networks are trained with the output loss, the cross-entropy of the constrained probabilities and the mean of $1-\cos(\varphi_t-\phi_t)$ over the phase outputs, where $\phi_t$ is the target phase. We use Adam with learning rate $3\times10^{-4}$, gradient clipping at 1, and batches of 128 samples. Every 400 updates, the loss is evaluated on 1024 fixed validation samples, and the model with the smallest validation loss is selected. A run counts as successful if both the model with the smallest validation loss and the model at the end of training meet the criterion of the respective experiment.

\section{Learning horizon in one dimension}\label{sec:horizon1d}
In this section, we elaborate on the one-dimensional model of the main text and on the data of Fig.~2.

The parent and the pivot are embedded in a sequence of otherwise unconstrained spins. In the phase version, every probability is $1/2$ and the pivot carries the phase $\pi x_{\rm parent}$, i.e., $\psi(x)\propto(-1)^{x_{\rm parent}x_{\rm pivot}}$; in the probability version, all phases vanish and the pivot equals its parent. Training samples are drawn from the target distribution, and every run uses $48\,000$ updates. With a skip link of length $s$, the GRU cell at site $t$ receives the state and spin of site $t-s$ as additional inputs, while its recurrent state remains that of site $t-1$, so that the network keeps the last $s$ states, $sD$ numbers, at a cut. A run learns the constraint if the probability of the correct outcome at the pivot, $(1+\cos)/2$ in the phase version, has a mean of at least 0.99 on 8192 test samples and of at least 0.95 for either value of the parent. The horizon $\ell^*$ is the largest span up to which all initializations learn the constraint.

Figures~2(b) and 2(c) use five initializations per span. In Fig.~2(d), we write the span as $\ell=sd$, where $d$ is the number of network steps from the parent to the pivot. We use ten initializations for $d=28$ to 48 in steps of two and five elsewhere. All initializations learn the bond for $d\le24$ and none for $d\ge56$, and the horizon lies between $d=30$ and 34 for every $s$. The GRU network of width 256 in Fig.~2(c) already fails for a few initializations at short spans. In these runs, the phase either falls just short of the criterion or is correct for only one of the two values of the parent, and longer training does not change it.

\begin{figure}[h]
 \includegraphics[width=2.775in]{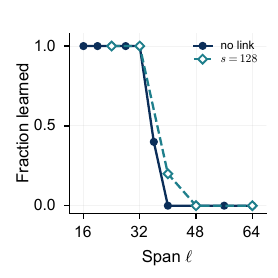}
 \caption{\label{fig:control}Fraction of five initializations of GRU networks of width 16 that learn the bond, without a skip link and with a link of length $s=128$, longer than every span.}
\end{figure}

A skip link also increases the memory of the network, since the cell has to keep the last $s$ states. To check that the horizon is enlarged by the shorter path and not by the larger memory, we train a network with a link of length $s=128$, longer than every span $\ell=24$ to 64 that we test. This network keeps 128 states at a cut, more than any network of Fig.~2, but the link never reaches from the parent to the pivot, so that the path between them is as long as without the link. Figure~\ref{fig:control} shows that its horizon is $\ell^*=32$, the same as without the link.

\begin{figure}[h]
 \includegraphics[width=2.775in]{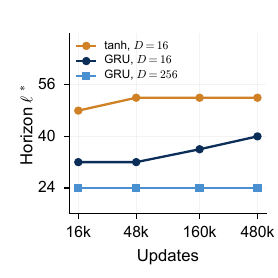}
 \caption{\label{fig:training}Horizon $\ell^*$ against the number of updates for the networks of Fig.~2(c), with five initializations each.}
\end{figure}

To test whether the horizon moves with longer training, we trained the networks of Fig.~2(c) for $480\,000$ updates with all other settings unchanged. Figure~\ref{fig:training} shows that a tenfold increase of the number of updates beyond the $48\,000$ used in Fig.~2 moves the horizon of GRU networks of width 16 only from $\ell^*=32$ to 40, and leaves the horizons of the tanh network and of the GRU network of width 256 unchanged.

\section{Learning on two-dimensional lattices}\label{sec:lattice}
In this section, we describe the networks, the training, and the success criterion used for Fig.~3 of the main text, and give further details on its panels.

\emph{Networks}---The plain networks are those of Sec.~\ref{sec:training}, in which information passes from one site to the next along the generation order. In the lattice-skip GRU network, the cell at site $t$ keeps the recurrent state of site $t-1$ and receives as additional inputs the states and spins of sites $t-L$ and $t-L+1$, which are the left and lower-left neighbors on the lattice. These two links are the only difference from the plain GRU network. The network therefore keeps the last $L$ states at a cut, $LD$ numbers. With these links, a horizontal bond is one step long in the network. For a cross with arms $(c-1,r)$, $(c,r\pm1)$, and center $(c,r)$, closing at $(c+1,r)$, the closing site reads the center through the link to $t-L$ and the lower arm through the link to $t-L+1$, while the center has read the left arm through its own link to $t-L$ and the upper arm through the sequential link. Every spin of a cross is thus at most two steps away from the site where the cross closes. The network is similar to the two-dimensional recurrent networks of Ref.~\cite{HibatAllah2020}, in which each site reads its previously generated horizontal and vertical neighbors. Our network additionally reads the lower-left neighbor.

\emph{Targets and training}---The spins of an $L\times L$ lattice are generated column by column, and every run uses $48\,000$ updates. For the states $\psi_{K,S}$, the output loss is the cross-entropy of the closing spin of every cross plus the mean of $1-\cos(\varphi_v-\pi x_u)$ over the bonds $(u,v)$. For the cluster state, all probabilities are $1/2$, the target phase of site $t$ is $\pi(x_{\rm up}+x_{\rm left})$, and the loss is the mean of $1-\cos$ of the phase error over all sites, on uniform samples.

\emph{Success criterion}---To decide whether a run has learned a state of the family, we require two conditions. First, the fidelity with the target,
\begin{equation}
 F=\Bigl|\sum_x\sqrt{p(x)q(x)}\,e^{i[\hat\phi(x)-\phi(x)]}\Bigr|^2,
\end{equation}
where $\psi=\sqrt p\,e^{i\phi}$ is the target and $\hat\psi=\sqrt q\,e^{i\hat\phi}$ the network, must be at least $0.95$ at the $95\%$ confidence level, as estimated from $32\,768$ samples of the target. Second, every constraint must be learned individually. The probability of the correct closing spin of a cross must be at least $0.99$ on average and at least $0.95$ for each of its 16 parent patterns, and the same holds for $(1+\cos(\varphi_v-\pi x_u))/2$ at every bond. The second condition also tells which crosses and bonds are learned. For the cluster state, a run is successful if its fidelity is at least $0.95$ and the mean of $\cos$ of the phase error is at least $0.98$ at every site.

\begin{figure}[h]
 \includegraphics[width=5.1in]{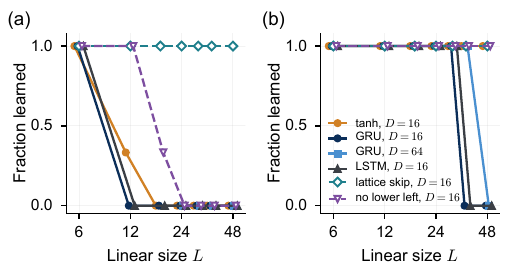}
 \caption{\label{fig:single}Fraction of three initializations that learn (a) one cross and (b) one bond on the same $L\times L$ lattice, for plain tanh, GRU, and LSTM networks and for the lattice-skip GRU network with and without the link to the lower-left neighbor. The curves are slightly shifted horizontally for visibility.}
\end{figure}

\emph{Single constraints}---In Fig.~3(b), one cross and one bond are placed on the same lattice, and networks of width 16 are trained with three initializations. Figure~\ref{fig:single} extends this comparison to plain tanh and LSTM networks, to a plain GRU network of width 64, and to a lattice-skip GRU network without the link to the lower-left neighbor. The plain GRU and LSTM networks lose the cross from $L=12$ on, and the tanh network learns it at $L=12$ in one of three initializations and loses it from $L=18$ on. The bond spans $L$ steps and is lost where $L$ exceeds the one-dimensional horizon of the network. The GRU and LSTM networks of width 16 lose it from $L=36$ on, consistent with the horizon $\ell^*=32$ of the GRU network, the GRU network of width 64 loses it at $L=48$, and the tanh network, whose horizon is $\ell^*=52$, learns it up to $L=48$ (Sec.~\ref{sec:horizon1d}). The lattice-skip network learns both constraints at every $L$. Without the lower-left link, the lower arm of a cross is $L-1$ steps away from the closing site, and the cross is learned at $L=18$ in only one of three initializations and lost from $L=24$ on, whereas the bond, which is still one step long, is learned at every $L$. This further shows that learning fails once correlated spins lie beyond the horizon in the network, and that a skip connection which brings them within the horizon makes the correlation learnable.

\emph{Memory needed for learning}---For Fig.~3(d), the cell width of lattice-skip GRU networks is scanned over $D=1$, 2, 3, 4, 6, 8, 12, and 16, with five initializations each, and $D_{\min}$ is the smallest width at which at least four of them succeed.

\section{Dependence of the horizon on the order and number of constraints}\label{sec:order}
In this section, we show that the horizon of a recurrent network depends on the order $k$ of a constraint and on the number $n$ of constraints that the network has to carry at once. The horizon $\ell^*(k,n)$ is thus a property of the architecture, and a constraint is learned only if the distance between its spins in the network lies within $\ell^*(k,n)$. With the horizons measured in one dimension, this criterion predicts the sizes at which plain networks fail on the lattice.

\begin{figure}[h]
 \includegraphics[width=5.1in]{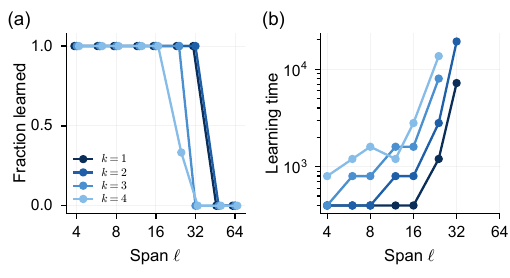}
 \caption{\label{fig:order}One-dimensional model in which the pivot carries the phase $\pi$ times the parity of $k$ adjacent parents, for GRU networks of width 16. (a) Fraction of three initializations that learn the constraint after $48\,000$ updates. (b) Median learning time, the number of updates until the validation loss falls below half its initial value. The curves for $k=1$ and 4 in (a) are slightly shifted horizontally for visibility.}
\end{figure}

\emph{Order of the constraint}---In the one-dimensional model of Sec.~\ref{sec:horizon1d}, we let the pivot carry the phase $\pi$ times the parity of $k$ adjacent parents, so that $k=1$ corresponds to a bond and $k=4$ to a cross. Figure~\ref{fig:order}(a) shows that the horizon of GRU networks of width 16 shrinks from $\ell^*=32$ for $k=1$ to $\ell^*=16$ for $k=4$. Figure~\ref{fig:order}(b) shows that the order matters already below the horizon, since at a given span the learning time grows with $k$. The same effect appears on the lattice at equal span. In Fig.~3(b), a cross at $L=12$ spans 24 steps in the plain GRU network and is not learned, whereas a bond at $L=24$, which spans the same number of steps, is learned.

The shorter horizon for higher orders can be understood in a minimal model of imperfect memory. Let $x_1,\ldots,x_k$ be the parents, independent and uniformly distributed bits. We assume that the network keeps a noisy copy $y_i=x_i\oplus e_i$ of each parent, where the errors $e_i$ are independent and $P(e_i=1)=(1-\rho_i)/2$. The parameter $\rho_i\in[0,1]$ measures how well parent $i$ is remembered, from $\rho_i=0$ for no memory to $\rho_i=1$ for perfect memory. The phase of the pivot is fixed by the sign $(-1)^{\sum_ix_i}$, which the network has to predict from $y$. Since $\mathbb E[(-1)^{e_i}]=\rho_i$, we have
\begin{equation}
 \mathbb E\bigl[(-1)^{\sum_ix_i}\big|y\bigr]=\prod_i\rho_i\,(-1)^{y_i}.
\end{equation}
For any prediction $g(y)$ with $|g(y)|\le1$, the correlation with the target therefore satisfies $\mathbb E[(-1)^{\sum_ix_i}g(y)]\le\prod_i\rho_i$, with equality for $g(y)=(-1)^{\sum_iy_i}$. The best achievable correlation thus equals $\rho_1$ for a single parent and the product $\rho_1\rho_2\cdots\rho_k$ for a parity of $k$ parents. If every parent is remembered with $\rho_i=1/2$, for example, the correlation is $1/2$ for a single bit and only $1/16$ for a parity of four bits.

This product has a direct consequence for training. Improving the memory of parent $i$ raises the best correlation by an amount proportional to $\prod_{j\ne i}\rho_j$, the memory of all other parents. At the beginning of training, when no parent is remembered well, partial memory of a single parent therefore barely improves the prediction, and a parity provides a much weaker training signal than a single bit. Since the memory of a parent decays along the path through the network, we expect this signal to fall off faster with the span for larger $k$, which is consistent with the shorter horizon in Fig.~\ref{fig:order}. This difficulty is the recurrent counterpart of the known hardness of learning parities~\cite{Kearns1998,ShalevShwartz2017,Abbe2021,Barak2022,Abbe2023,Kumar2026}.

\begin{figure}[h]
 \includegraphics[width=2.775in]{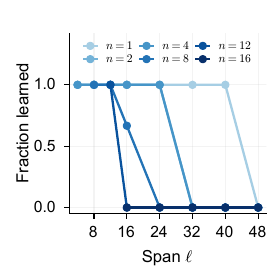}
 \caption{\label{fig:multibond}One-dimensional model with $n$ bonds of span $\ell$ that cross the same cuts. Fraction of three initializations of plain GRU networks of width 64 that learn all $n$ bonds after $48\,000$ updates. The curves for $n=2$ and 4 coincide.}
\end{figure}

\emph{Number of constraints}---The horizon also shrinks when several constraints are open at the same time. We place $n$ bonds of span $\ell$ in the one-dimensional model, with consecutive parents $u_i$ and pivots $v_i=u_i+\ell$, so that for $\ell\ge n$ all $n$ bonds cross the same cuts. Plain GRU networks of width 64, which can store four times the memory needed for the largest $n=16$, are trained as in Fig.~2 with three initializations, and a run counts as successful if all $n$ bonds are learned. Figure~\ref{fig:multibond} shows that the horizon shrinks from $\ell^*=40$ for a single bond to 24 for two and four bonds and to 12 for eight and twelve bonds, while sixteen bonds are not learned even at $\ell=16$. At this width, the horizon of a single bond is larger than the value $\ell^*=32$ found at width 16. Close to the horizon, the runs that fail learn part of the bonds, while the other bonds remain on the plateau.

\emph{Learning on the lattice}---The two dependences above are measured in one dimension, where the order, the number, and the span of the constraints can be varied independently. To apply the criterion to a two-dimensional lattice, we determine for each constraint its order $k$, the number $n$ of constraints that are open at the same time, and the number of steps $d$ between its spins in the network, and compare $d$ with the horizon $\ell^*(k,n)$ measured in one dimension. We now carry out this comparison for Fig.~3 of the main text. In the plain GRU network of Fig.~3(b), the bond extends over $L$ steps and the cross over $2L$ steps. The cross should therefore be lost once $2L$ exceeds the horizon $\ell^*=16$ for $k=4$, i.e., for $L$ above 8, and the bond once $L$ exceeds the horizon $\ell^*=32$ for $k=1$. Figure~3(b) shows that the cross is indeed lost from $L=12$ on and the bond from $L=36$ on. In the cluster state, $L$ bonds of span $L$ cross every cut, which corresponds to the densely packed case $\ell=n$. In one dimension, eight and twelve densely packed bonds are learned, but sixteen are not. Figure~3(c) shows that plain networks lose the cluster state from $L=12$ on, close to this size and far below the horizon of a single bond. In the lattice-skip network, finally, every constrained spin is at most two steps away from the site where its constraint closes, well within the horizon. Figure~3 shows that both examples are then learned at every $L$.

\section{Transformers}\label{sec:transformer}
In this section, we show that plain transformers fail on the cross as well, and that a fixed attention window, the counterpart of the lattice-skip links, makes the states $\psi_{K,S}$ learnable. In a transformer, the output at site $t$ depends directly on every earlier spin, so that any two spins are a single step apart.

\begin{figure}[h]
 \includegraphics[width=5.1in]{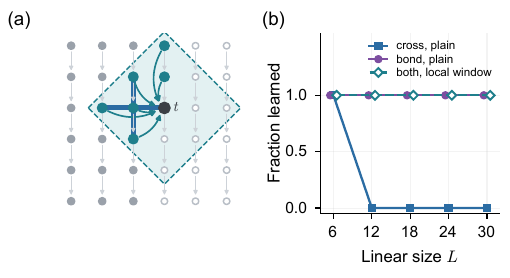}
 \caption{\label{fig:window}Transformers on the lattice. (a) Attention window of the local-window transformer on a $6\times6$ lattice generated column by column (gray arrows). Site $t$ (dark), which closes a cross (blue), attends only to the earlier sites within Manhattan distance 2 (teal, inside the dashed square), which include the four other spins of the cross. The plain transformer attends to all earlier sites. Open circles mark the sites generated after $t$. (b) Fraction of three initializations of plain and local-window transformers of width 40 that learn one cross and one bond on the same lattice, as in Fig.~3(b). The curves for the bond and for the local-window transformer are slightly shifted horizontally for visibility.}
\end{figure}

\emph{Networks}---The transformer we consider has one layer with two attention heads, width 40, and learned position embeddings. The output at site $t$ is computed from a weighted sum over all earlier sites, with attention weights that depend on the spins. In the local-window transformer, we only restrict which sites enter this sum. As shown in Fig.~\ref{fig:window}(a), site $t$ attends only to the earlier sites within Manhattan distance 2 on the lattice, at most six of them. The window is fixed, does not grow with $L$, and contains the four other spins of a cross that closes at $t$ and the other end of a bond that ends at $t$. Both transformers are trained with the output loss for $48\,000$ updates, with a learning rate of $3\times10^{-4}$ that is held constant for $32\,000$ updates and then decays to $3\times10^{-5}$ along a cosine.

\emph{Learning on the lattice}---Figure~\ref{fig:window}(b) shows that the plain transformer loses the cross from $L=12$ on, like the plain recurrent networks, although it learns the bond at every $L$. The local-window transformer, in contrast, learns both at every $L$ up to 30. The same holds for the states $\psi_{K,S}$ with $S=0$ and $S=K$ and $L=12$ to 30. The plain transformer learns every bond but none of the crosses, apart from one cross in a single run, whereas the local-window transformer learns these states at every $L$. Only in two of these runs does the model at the end of training lose one or two of the crosses that the selected model has learned. The fixed window thus plays for the transformer the role that the lattice-skip links play for the recurrent network.

\section{Robustness to the training procedure}\label{sec:robust}
In this section, we show that the failure of plain networks on the states $\psi_{K,S}$ persists under other parametrizations, learning-rate schedules, and training budgets. We further show that it persists in variational energy minimization, in which lattice-skip networks reach the exact ground state.

\emph{Parametrization and schedule}---We trained plain networks on the state $\psi_{K,S}$ with $L=24$, $K=4$, and $S=0$ in several further configurations. In the first, GRU and tanh networks of width 16 and 32 share their recurrent weights across all sites and keep site-dependent biases and output heads. In the others, site-dependent GRU networks of width 16 are trained with a constant learning rate of $10^{-4}$ or $3\times10^{-3}$, or with a linear warmup to $10^{-3}$ or $3\times10^{-3}$ over the first $5\%$ of the updates followed by a cosine decay. All of these runs use $96\,000$ updates, twice the budget of Fig.~3, and one of them is continued to $384\,000$ updates. None of them learns a single cross. Every run ends on the plateau on which the unconstrained outputs are learned and every constrained output stays at $1/2$.

\emph{Variational energy minimization}---The state $\psi_{K,S}$ is the unique ground state of the stabilizer Hamiltonian $H=-\sum_g g$, a sum of $N$ commuting generators $g$. For a cross $c$ with sites $c_0,\ldots,c_4$, the generators are $Z_c=\prod_kZ_{c_k}$ and $X_{c_k}X_{c_{k+1}}$ for $k=0,\ldots,3$. For a bond $(u,v)$, they are $X_uZ_v$ and $X_vZ_u$, and every other site $i$ contributes $X_i$. The ground-state energy is therefore $-N$. On the plateau, the energy is $-(N-K^2-2S)$, and every learned cross lowers it by 1 and every learned bond by 2. In variational training, the network draws 128 configurations at every update, and the parameters are updated with the standard gradient estimator $2\,\mathrm{Re}\,\mathbb E[(E_{\rm loc}-E)\,\partial_\theta\log\psi^*]$ for $96\,000$ updates, without any samples of the target state. Table~\ref{tab:variational} shows the results at $L=24$. Plain tanh and GRU networks remain on the plateau and learn at most one of the four bonds. In contrast, lattice-skip GRU networks of width 16 reach the exact ground-state energy in every run within about $6000$ updates, with fidelities above $0.9998$. As in supervised fitting, the connections of the network thus decide whether the variational search finds the state.

\begin{table}[h]
\caption{\label{tab:variational}Variational energy minimization at $L=24$ and $K=4$. Numbers of crosses and bonds learned and energy of the network at the end of training, with one entry per initialization. The ground-state energy is $-576$.}
\begin{ruledtabular}\begin{tabular}{lrrlll}
Network & $D$ & $S$ & Crosses (of 16) & Bonds (of 4) & Energy\\
tanh & 10 & 0 & 0, 0 & -- & $-560.1$, $-560.2$\\
tanh & 32 & 0 & 0, 0 & -- & $-560.1$, $-560.2$\\
tanh & 16 & 4 & 0, 0 & 1, 1 & $-554.2$, $-554.1$\\
GRU & 16 & 0 & 0, 0 & -- & $-560.1$, $-560.2$\\
GRU & 16 & 4 & 0, 0 & 0, 1 & $-552.3$, $-554.2$\\
lattice-skip GRU & 16 & 0 & 16, 16 & -- & $-576.0$, $-576.0$\\
lattice-skip GRU & 16 & 4 & 16, 16 & 4, 4 & $-576.0$, $-576.0$\\
\end{tabular}\end{ruledtabular}
\end{table}